\pdfoutput=1
\documentclass[reprint,aps,prb,amsmath,amssymb,superscriptaddress,floatfix,citeautoscript]{revtex4-1}\usepackage[T1]{fontenc}
\usepackage[utf8]{inputenc}
\usepackage{amsmath}
\usepackage{xcolor}
\usepackage{hyperref}
\usepackage{booktabs}
\usepackage{multirow}
\usepackage{tikz}

\usepackage{physics,amsmath}
\usepackage{braket}
\usepackage{babel}
\usepackage{graphicx}
\usepackage{ulem}

\begin{document}
\title{Local Correlation in Auxiliary-Field Quantum Monte Carlo with Perturbative Coupled-Cluster Trial Wavefunctions}
\author{Yichi Zhang}
\email{zhangych98@gmail.com}
\affiliation{Department of Physics, University of Colorado, Boulder, CO 80302, USA}
\author{Sandeep Sharma}
\email{sanshar@gmail.com}
\affiliation{Department of Chemistry, University of Colorado, Boulder, CO 80302, USA}
\affiliation{Division of Chemistry and Chemical Engineering, California Institute of Technology, Pasadena, California 91125, USA}
\affiliation{Marcus Center for Theoretical Chemistry, Pasadena, CA 91125, USA}

\begin{abstract}
Auxiliary-field quantum Monte Carlo with perturbative coupled-cluster singles-and-doubles trial wavefunctions (AFQMC/pt2CCSD) is a size-extensive method that reaches accuracy beyond CCSD(T). In this work, we introduce a local formulation of the method based on local natural orbital (LNO) theory, whereby the AFQMC/pt2CCSD energy is partitioned into fragment contributions, each of which is evaluated in a compact local interacting space (LIS). The resulting LNO-AFQMC/pt2CCSD method scales quadratically with system size at a fixed total stochastic error, and the cost of the local energy evaluation of each fragment scales quartically with the size of its LIS. In benchmarks against canonical references for the total energy of a (H$_2$O)$_{17}$ cluster, the spin-state splitting of the hexaaquairon(II) complex Fe(H$_2$O)$_6^{2+}$, and 11 isomerization reactions of the ISOL24 data set, LNO-AFQMC/pt2CCSD recovers the reference energies to within chemical accuracy with an LIS much smaller than the entire system. Finally, we study the quintet--triplet splitting and the reaction barrier of the iron disilylhydrazido complex [compound \textbf{5a} and its transition state \textbf{TS} to \textbf{6a} of Bhutto \textit{et al.}, J.~Am.\ Chem.\ Soc.\ \textbf{145}, 4626 (2023)] using the method developed in this work.
\end{abstract}

\maketitle

\setlength{\tabcolsep}{10pt}

\section{Introduction}

Auxiliary-field quantum Monte Carlo (AFQMC) is a stochastic electronic-structure method that obtains the ground-state energy by projecting an initial wavefunction onto the ground state in imaginary time~\cite{blankenbecler1981monte, sugiyama1986auxiliary, motta2018ab, lee2022twenty}. The two-body Coulomb interaction is decoupled into one-body operators coupled to auxiliary fields through the Hubbard--Stratonovich transformation~\cite{hubbard1959calculation, stratonovich1957method}, and the resulting high-dimensional integral over the fields is evaluated by random walks of Slater determinants. The sign or phase problems~\cite{loh1990sign, motta2018ab} of sampling a fermionic wavefunction can be controlled by the constrained path or phaseless approximations~\cite{zhang2003quantum}. In both approximations, the open-ended random walk is constrained by a trial wavefunction $\Psi_T$ so that the walker weights remain real and positive. The phaseless AFQMC energy is
\begin{equation}
    E = \frac{\sum_\phi w_\phi E_L(\phi)}{\sum_\phi w_\phi}, \label{eq:e_afqmc}
\end{equation}
where $\phi$ is a single-determinant walker, $w_\phi$ is its weight, and the local energy is
\begin{equation}
    E_L(\phi) = \frac{\braket{\Psi_T|H|\phi}}{\braket{\Psi_T|\phi}}. \label{eq:e_loc}
\end{equation}

A single Slater determinant from Hartree--Fock (HF) theory is the simplest choice for $\Psi_T$, and the use of more sophisticated trial wavefunctions to reduce both the phaseless bias and the stochastic noise has become an active area of research~\cite{mahajan2021taming}. Examples include matrix product state (MPS)~\cite{jiang2025unbiasing}, selected configuration interaction (SCI)~\cite{mahajan2022selected}, and variational AFQMC (VAFQMC)~\cite{xiao2025implementing} trials.

Mahajan and co-workers~\cite{mahajan2025beyond} showed that configuration-interaction singles and doubles (CISD) trial wavefunctions deliver accuracy beyond coupled-cluster (CC) singles and doubles with perturbative triples [CCSD(T)]~\cite{paldus1999critical, bartlett2007coupled, raghavachari1989fifth} at a lower computational scaling for small and medium-sized systems. The resulting method, AFQMC/CISD, is however not size extensive: the CISD trial lacks the disconnected excitations beyond doubles that become essential in extended systems. As a consequence, its accuracy deteriorates as the system grows, and the method loses its advantage over the size-extensive CCSD(T).

To overcome this limitation, we recently proposed an AFQMC method in which the coupled-cluster singles-and-doubles (CCSD)~\cite{cizek1966correlation, purvis1982full} trial wavefunction is treated perturbatively (AFQMC/pt2CCSD)~\cite{zhang2026size}. The singles operator $e^{T_1}$ is applied exactly by means of the Thouless theorem~\cite{thouless1960stability, thouless1961vibrational}, while $e^{T_2}$ is expanded to an order that preserves size extensivity. For small and medium-sized systems the method matches the small stochastic noise of AFQMC/CISD and shows a relatively small loss in accuracy. For large systems, its size extensivity gives it a decisive advantage over AFQMC/CISD. Furthermore, unlike other methods based on many-body perturbation theory, it is robust against the infrared divergence.

In this work, we extend the local natural orbital (LNO) formulation of AFQMC developed by Kurian and co-workers for HF trials~\cite{kurian2023toward} to the perturbative CCSD trial of AFQMC/pt2CCSD. The short range of dynamical correlation~\cite{pulay1983localizability, saebo1993local, boughton1993comparison,neese2009efficient, riplinger2013efficient, riplinger2013natural,hampel1996local,prodan2005nearsightedness,kohn1996density, goedecker1999linear,georges1996dynamical,knizia2012density} allows us to retain a compact set of occupied and virtual LNOs for each fragment~\cite{rolik2013efficient, nagy2018optimization, nagy2019approaching, ye2024periodic}. In LNO-AFQMC/pt2CCSD, the canonical energy is partitioned exactly into a sum of fragment contributions. Evaluating each fragment in its local interacting space (LIS) reduces the cost of the local energy contraction from fifth order in the number of orbitals of the system to fourth order in the number of orbitals of the LIS. The local formulation also removes the contribution to the variance that grows quadratically with the system size.

The remainder of the article is organized as follows: Sec.~\ref{sec:theory} presents the theory of LNO-CCSD and LNO-AFQMC/pt2CCSD, and discusses the computational scaling. In Sec.~\ref{sec:result} we benchmark LNO-AFQMC/pt2CCSD against canonical results for a (H$_2$O)$_{17}$ cluster, the spin-state splitting of Fe(H$_2$O)$_6^{2+}$ and a subset of the ISOL24 isomerization reactions, and apply it to the spin-state energetics of an iron complex. In Sec.~\ref{sec:conclusion} we summarize the advantages and limitations of the method and outline directions for future work. Further details and the data supporting this work are given in the supplementary material. Throughout, we assume familiarity with AFQMC itself and do not review its background theory; the derivation of the phaseless constraint and of the local energy with correlated trial wavefunctions can be found in the reviews of Refs.~\citenum{motta2018ab} and \citenum{lee2022twenty}. The details of canonical AFQMC/pt2CCSD can be found in Ref.~\citenum{zhang2026size}.

\section{Theory}
\label{sec:theory}

In the original LNO approach, one first localizes the canonical occupied HF orbitals and treats each localized orbital as a fragment~\cite{rolik2013efficient,nagy2018optimization}. For each fragment, one uses its second-order M{\o}ller--Plesset (MP2) density matrix to select the occupied and virtual natural orbitals needed to evaluate its contribution to the correlation energy. Fragments can be more generally defined using any orthonormal set of localized orbitals that spans the occupied HF space~\cite{ye2024periodic}. This work uses atom-centered intrinsic atomic orbitals (IAOs)~\cite{knizia2013intrinsic}, and the IAOs on each heavy atom are grouped into one fragment with its bonded hydrogens.

In Sec.~\ref{sec:lnoccsd} we partition the CCSD correlation energy into fragment contributions and construct the LIS for each fragment, and Sec.~\ref{sec:uhf-lis} gives the construction for an unrestricted reference. Section~\ref{sec:liscd} describes the Cholesky decomposition of the two-electron integrals in the LIS for restricted and unrestricted references, Sec.~\ref{sec:lnoafqmc_pt2ccsd} illustrates the AFQMC partition with two diagrams, and Sec.~\ref{sec:disc} relates the sampling cost to the target statistical error. The derivation of each term of the LNO-AFQMC/pt2CCSD energy is given in detail in Sec.~S1 of the supplementary material.

\subsection{LNO-CCSD}
\label{sec:lnoccsd}
AFQMC/pt2CCSD is based on a perturbative expansion of the CCSD trial wavefunction; consequently, LNO-AFQMC/pt2CCSD also requires solving the CCSD equations within the same LIS for each fragment. The well-established LNO-CC algorithm also serves as a convenient example for introducing the motivation and theory behind LNO. We briefly outline the method following the work of Ye and co-workers~\cite{ye2024periodic}; see also Refs.~\citenum{kurian2023toward} and \citenum{nagy2018optimization}. The canonical CC correlation energy is
\begin{equation}
    E_{\text{CC}} = \sum_{ijab} \tau_{iajb} (2v_{iajb} - v_{ibja}). \label{eq:can_cc}
\end{equation}
Here and throughout this paper, the indices $i,j,k,\dots$ denote occupied orbitals, $a,b,c,\dots$ denote virtual orbitals, and $p,q,r,\dots$ denote general orbitals; $h_{pq}$ and $v_{pqrs}=(pq|rs)$ are the one- and two-electron integrals, the latter in chemists' notation. The quantity
$\tau_{iajb} = t_{iajb} + t_{ia} t_{jb}$ is the CI double-excitation amplitude constructed from the CC singles $t_{ia}$ and doubles $t_{iajb}$. Equation~\eqref{eq:can_cc} assumes a HF reference, for which the singles contribution $2\sum_{ia}f_{ia}t_{ia}$ vanishes by Brillouin's theorem, $f_{pq}$ being the Fock matrix. Equation~\eqref{eq:can_cc} can be partitioned exactly into fragment form
\begin{equation}
\begin{split}
    E_{\text{CC}} &= \sum_F E_{\text{CC}}^F, \\
    E_{\text{CC}}^F &= \sum_{I\in F}\sum_{jab}\tau_{Iajb}
    (2v_{Iajb}-v_{Ibja}), \label{eq:lnocc_orb_raw}
\end{split}
\end{equation}
where $\tau_{Iajb}=\sum_i \tau_{iajb}U_{iI}$, $v_{Iajb}=\sum_k U^\dagger_{Ik}v_{kajb}$, and $U_{pI}=\braket{\chi^{\text{MO}}_p|\chi^{\text{LO}}_I}$ is the overlap between a canonical molecular orbital (MO) and a local orbital (LO). Equation~\eqref{eq:lnocc_orb_raw} follows from the insertion of the identity
\begin{equation}
    \sum_I U_{iI}U^\dagger_{Ik}=\delta_{ik}, \label{eq:identity}
\end{equation}
which holds when the span of the LOs contains the occupied HF space. Pipek--Mezey~\cite{pipek1989fast}, Boys~\cite{foster1960canonical}, and intrinsic bond orbital~\cite{knizia2013intrinsic} localization rotate the occupied MOs among themselves. The IAOs used here span both the occupied space and the valence part of the virtual space. The partition is exact: $\tau_{iajb}$ is built from the canonical CCSD amplitudes, and $i,j,a,b$ run over the full occupied and virtual spaces.

The LNO approximation enters when the CCSD calculation is restricted to a compact orbital space for each fragment. We describe the construction for a restricted HF reference here and give its unrestricted counterpart in Sec.~\ref{sec:uhf-lis}. We retain the occupied and virtual projections of the fragment LOs. Their span defines the internal space $A_F^{\rm in}$, obtained from the left singular vectors with nonzero singular values of the occupied and virtual overlap matrices $U^F_{\rm occ}$ and $U^F_{\rm vir}$, the blocks of $U$ between the occupied or virtual MOs and the LOs of $F$. We select additional orbitals from the orthogonal complement, the external space, using the fragment MP2 density matrix~\cite{moller1934note,ye2024periodic}. For real spin-restricted orbitals, its occupied and virtual blocks are
\begin{equation}
\begin{split}
 D^F_{ij} &= 2\sum_{k\in F_o}\sum_{ab} t_{iakb}^{(1)}
     (2t_{jakb}^{(1)}-t_{jbka}^{(1)}), \\
 D^F_{ab} &= \sum_{i\in F_o}\sum_{jc}\Big[
     2(t_{iajc}^{(1)}t_{ibjc}^{(1)}+t_{icja}^{(1)}t_{icjb}^{(1)}) \\
 &\hspace{5em} -t_{icja}^{(1)}t_{ibjc}^{(1)}-t_{iajc}^{(1)}t_{icjb}^{(1)}\Big],
 \end{split}
 \label{eq:lno-density}
\end{equation}
where $F_o$ is the set of internal occupied orbitals that overlap significantly with the fragment and $t^{(1)}$ denotes the first-order (MP2) doubles amplitudes. For each block $s\in\{\mathrm{occ},\mathrm{vir}\}$, we diagonalize $D_s^F$ in the external space. Denoting the resulting LNOs and eigenvalues by $\chi^F_{s\mu}$ and $\lambda^F_{s\mu}$, we obtain the LIS
\begin{equation}
 A_F=A_F^{\rm in}
 \bigoplus_{s\in\{\mathrm{occ},\mathrm{vir}\}}
 \operatorname{span}\{\chi^F_{s\mu}:\lambda^F_{s\mu}>\xi_s\},
\end{equation}
where $\xi_{\rm occ}$ and $\xi_{\rm vir}$ are the LNO thresholds. The derivation of the fragment density matrix and further details of the construction can be found in Ref.~\citenum{ye2024periodic}.

We solve the CCSD equations in $A_F$ and use the resulting fragment amplitudes $\tau^F$ to approximate Eq.~\eqref{eq:lnocc_orb_raw} as
\begin{equation}
 E_{\text{CC}}^F \simeq \sum_{I\in F}
 \sum_{\substack{j,a,b\in A_F}}
 \tau^F_{Iajb}(2v_{Iajb}-v_{Ibja}), \label{eq:lnocc_orb}
\end{equation}
where $\tau^F_{Iajb}$ is obtained from the CCSD amplitudes computed in the local interacting space $A_F$ of fragment $F$. Equation~\eqref{eq:lnocc_orb} becomes exact as the LNO thresholds approach zero.

\subsection{Unrestricted LNO}
\label{sec:uhf-lis}

For a spin-unrestricted HF (UHF) reference, Eq.~\eqref{eq:identity} holds separately for the $\alpha$ and $\beta$ occupied orbitals. For each spin $\sigma$, the occupied projections of the IAOs on fragment $F$ span the internal space $A_F^{{\rm in},\sigma}$. As in the restricted case, the occupied combinations with significant fragment weight span $F_o^\sigma$. For real orbitals, the $\alpha$ hole and particle density matrices are
\begin{equation}
\begin{aligned}
 D^{F,\alpha}_{ij}
 &= \sum_{Kab} T_{Kaib}T_{Kajb}
    +2\sum_{\bar K\bar a b}t_{\bar K\bar a i b}t_{\bar K\bar a j b},\\
 D^{F,\alpha}_{ab}
 &= \sum_{Kic}T_{Kaic}T_{Kbic}
    +\sum_{K\bar i\bar c}t_{Ka\bar i\bar c}t_{Kb\bar i\bar c}\\
 &\quad +\sum_{\bar K i\bar c}t_{\bar K\bar c i a}t_{\bar K\bar c i b}.
\end{aligned}
\label{eq:ulno-density}
\end{equation}
Unbarred and barred indices denote $\alpha$ and $\beta$ orbitals, with $K\in F_o^\alpha$ and $\bar K\in F_o^\beta$. Here $t_{Kaib}$ is the direct MP2 amplitude with a semicanonical fragment hole $K$, and $T_{Kaib}=t_{Kaib}-t_{Kbia}$ for equal spins. Exchanging the spin labels gives the $\beta$ blocks. For a closed-shell reference, each spin block of Eq.~\eqref{eq:ulno-density} reduces to Eq.~\eqref{eq:lno-density}.

For each spin, we diagonalize the hole density in the occupied space orthogonal to $A_F^{{\rm in},\sigma}$ and the particle density in the full correlated virtual space. The eigenvectors $\chi^{F,\sigma}_{s\mu}$ with eigenvalues $\lambda^{F,\sigma}_{s\mu}$ above the occupied or virtual threshold give
\begin{equation}
\begin{aligned}
 A_F^\sigma &= A_F^{{\rm in},\sigma} \bigoplus_{s\in\{\mathrm{occ},\mathrm{vir}\}}
   \operatorname{span}\{\chi^{F,\sigma}_{s\mu}:\lambda^{F,\sigma}_{s\mu}>\xi_s\},\\
 A_F &= (A_F^\alpha\otimes\ket{\alpha})\oplus(A_F^\beta\otimes\ket{\beta}).
\end{aligned}
\label{eq:ulno-lis}
\end{equation}
Solving the unrestricted CCSD equations in $A_F$ gives the fragment correlation energy
\begin{equation}
 E_{\mathrm{CC}}^F \simeq \frac12\sum_{\sigma,\sigma'}\sum_{I\in F}
 \sum_{\substack{a\in A_F^\sigma\\ j,b\in A_F^{\sigma'}}}
 \tau^{F,\sigma\sigma'}_{Iajb}\,v^{\sigma\sigma'}_{Iajb}.
 \label{eq:ulno-energy}
\end{equation}
As in Eq.~\eqref{eq:lnocc_orb}, the index $I$ projects one occupied leg of each tensor using the overlaps between the fragment IAOs and the retained occupied orbitals of spin $\sigma$. Here $v$ is the direct Coulomb integral and $\tau$ is the CI doubles amplitude formed from the fragment CC singles and doubles, antisymmetrized for equal spins.

\subsection{LIS Cholesky Decomposition}
\label{sec:liscd}

AFQMC requires the two-electron integrals in a factorized form, $v_{pqrs}=\sum_g L^g_{pq}L^g_{rs}$, in which every vector $L^g$ couples to one auxiliary field of the Hubbard--Stratonovich transformation~\cite{zhang2003quantum,motta2018ab}. The cost of propagation and local energy evaluation is proportional to the number of auxiliary vectors $N_g$. In LNO-AFQMC, the factorization therefore has to be compressed into the LIS as well.

The LNO algorithm uses the density fitting (DF) approximation~\cite{whitten1973coulombic, weigend2002fully} to avoid storing the four-index Coulomb integrals. In the atomic-orbital (AO) basis, the integrals are approximated as $(\mu\nu|\lambda\kappa) \simeq \sum_{Q=1}^{N_{\rm aux}} B^Q_{\mu\nu}B^Q_{\lambda\kappa}$, where $Q$ labels the $N_{\rm aux}$ functions of the auxiliary basis. For each fragment, the three-index tensor $B$ is transformed into the LIS,
\begin{equation}
    B^Q_{pq} = \sum_{\mu\nu} C^\dagger_{p\mu}B^Q_{\mu\nu}C_{\nu q},
    \qquad p,q\in A_F, \label{eq:df_lis}
\end{equation}
where $C$ contains the AO coefficients of the orbitals of the LIS. The integrals in the LIS are then $v_{pqrs}\simeq\sum_Q B^Q_{pq}B^Q_{rs}$. The transformation restricts the two orbital indices to the LIS, but $Q$ still runs over the auxiliary basis of the entire system, so most of the $N_{\rm aux}$ auxiliary vectors are redundant.

This redundancy can be removed with a pivoted incomplete Cholesky decomposition~\cite{beebe1977simplifications,koch2003reduced} of the Coulomb integrals in the LIS. The decomposition does not need all the elements of $v_{pqrs}$ at the same time: it uses only the diagonal terms and one column for each Cholesky vector, both of which are evaluated directly from $B$. The full four-index tensor is therefore never formed. The algorithm stops when the largest diagonal element of the residual falls below a threshold $\eta$, which bounds the error of every integral in the LIS, and gives
\begin{equation}
    v_{pqrs} \simeq \sum_{g=1}^{N_g} L^g_{pq}L^g_{rs}. \label{eq:lischol}
\end{equation}
The number of auxiliary vectors $N_g$ therefore depends only on the size of $A_F$, not on that of the whole system.

For an unrestricted reference, the LIS is constructed independently for each spin, so that $A_F^\alpha$ and $A_F^\beta$ are spanned by different orbitals, with coefficients $C^\alpha$ and $C^\beta$, and in general have different dimensions $n_\alpha\neq n_\beta$. The Coulomb interaction couples the two spins, and the Hubbard--Stratonovich transformation requires it to be written as a sum of squares of spin-summed one-body operators,
\begin{equation}
    H_2 = \frac{1}{2}\sum_g\Big(\sum_{pq}L^{g,\alpha}_{pq}a^\dagger_{p\alpha}a_{q\alpha} + \sum_{pq}L^{g,\beta}_{pq}a^\dagger_{p\beta}a_{q\beta}\Big)^2.
\end{equation}
In the standard AFQMC propagator, the same auxiliary field $x_g$ acts on both spins through a single Cholesky vector $g$. Its two orbital matrices $L^{g,\alpha}$ and $L^{g,\beta}$ generally differ because they act in different LIS orbital spaces. Their products must reproduce the mixed-spin Coulomb integrals as well as the same-spin integrals,
\begin{equation}
    v^{\sigma\sigma'}_{pqrs} \simeq \sum_{g=1}^{N_g} L^{g,\sigma}_{pq}L^{g,\sigma'}_{rs}, \label{eq:uchol}
\end{equation}
where $\sigma,\sigma'\in\{\alpha,\beta\}$, $p,q\in A_F^\sigma$ and $r,s\in A_F^{\sigma'}$. Decomposing the $\alpha\alpha$ and $\beta\beta$ blocks separately would yield two unrelated sets of vectors that do not reproduce the $\alpha\beta$ block. We therefore concatenate the orbital pairs of the two spins into a single index and form the matrix of all spin blocks,
\begin{equation}
    V = \begin{pmatrix} v^{\alpha\alpha} & v^{\alpha\beta} \\
                        v^{\beta\alpha} & v^{\beta\beta} \end{pmatrix}, \label{eq:ulis_gram}
\end{equation}
whose elements can be evaluated by $V_{xy} = \sum_Q B^Q_xB^Q_y$, where $B^Q_x$ is obtained from Eq.~\eqref{eq:df_lis} with $C^\alpha$ or $C^\beta$, according to the spin of the pair $x$. The matrix $V$ is decomposed with the same procedure as in the restricted case, and splitting each vector $L^g_x$ into its $\alpha$ and $\beta$ parts gives the $L^{g,\alpha}_{pq}$ and $L^{g,\beta}_{pq}$ of Eq.~\eqref{eq:uchol}, again without forming the four-index tensor.

\subsection{LNO-AFQMC/pt2CCSD}
\label{sec:lnoafqmc_pt2ccsd}

The AFQMC/pt2CCSD energy~\cite{zhang2026size} contains local elements of the form
\begin{equation}
 \tilde E_{n,m}(\phi) =
 \frac{\braket{\tilde \Psi_0|(T_2^\dagger)^n H^m|\phi}}
      {\braket{\tilde \Psi_0|\phi}}, \label{eq:etilde_mn}
\end{equation}
where $\ket{\tilde \Psi_0} = e^{T_1} \ket{\Psi_0}$ is a single determinant with the HF occupied and virtual orbitals mixed. This form is inconvenient for the fragment partition of Sec.~\ref{sec:lnoccsd}, whose projectors act on occupied indices of the original HF determinant. To recover the reference HF bra, we commute $e^{T_1^\dagger}$ past $(T_2^\dagger)^n$ and insert $e^{-T_1^\dagger}e^{T_1^\dagger}=1$ between $H^m$ and the walker. Because $[T_1^\dagger,T_2^\dagger]=0$, the local energy element of Eq.~\eqref{eq:etilde_mn} is exactly
\begin{equation}
 \bar E_{n,m}(\phi)
 = \frac{\braket{\Psi_0|(T_2^\dagger)^n \bar H^m|\bar\phi}}
        {\braket{\Psi_0|\bar\phi}},
 \label{eq:ebar_mn}
\end{equation}
where
\begin{equation}
 \bar H=e^{T_1^\dagger}H e^{-T_1^\dagger},
 \qquad |\bar\phi\rangle=e^{T_1^\dagger}|\phi\rangle.
 \label{eq:t1_transform}
\end{equation}
Since $T_1^\dagger$ is a one-body operator, $|\bar\phi\rangle$ remains a Slater determinant and $\bar H$ has transformed one- and two-electron integrals $\bar h$ and $\bar v$ (Sec.~S1.1 of the supplementary material). The energy then reads
\begin{equation}
    E = \bar{E}^{[0]} + \bar{E}^{[1]}, \label{eq:ept2_bar}
\end{equation}
where the zeroth- and first-order terms are
\begin{equation}
\begin{split}
    \bar{E}^{[0]} = & \frac{\sum_{\phi} w'_{\phi} \bar{E}_{0,1}(\phi)}{\sum_{\phi }w'_{\phi}},\\
    \bar{E}^{[1]} = & \frac{\sum_{\phi} w'_{\phi} \bar{E}_{1,1}(\phi)}{\sum_{\phi }w'_{\phi}} \\
    & - \frac{\sum_{\phi }w'_{\phi} \bar{E}_{1,0}(\phi)}{\sum_{\phi }w'_{\phi}}\frac{\sum_{\phi }w'_{\phi} \bar{E}_{0,1}(\phi)}{\sum_{\phi }w'_{\phi}}.
\end{split} \label{eq:ept2_terms}
\end{equation}

The averages in Eq.~\eqref{eq:ept2_terms} are taken with the modified weights $w'_\phi = w_\phi \braket{\Psi_0|\bar{\phi}}/\braket{\Psi_0|\phi}$. The walkers are importance sampled with the HF determinant $\Psi_0$ as the guiding wavefunction, whereas the local quantities of Eq.~\eqref{eq:ebar_mn} are normalized by the overlap $\braket{\Psi_0|\bar{\phi}} = \braket{e^{T_1}\Psi_0|\phi}$ with the $T_1$-rotated determinant, so that the ratio of the two overlaps enters every average.

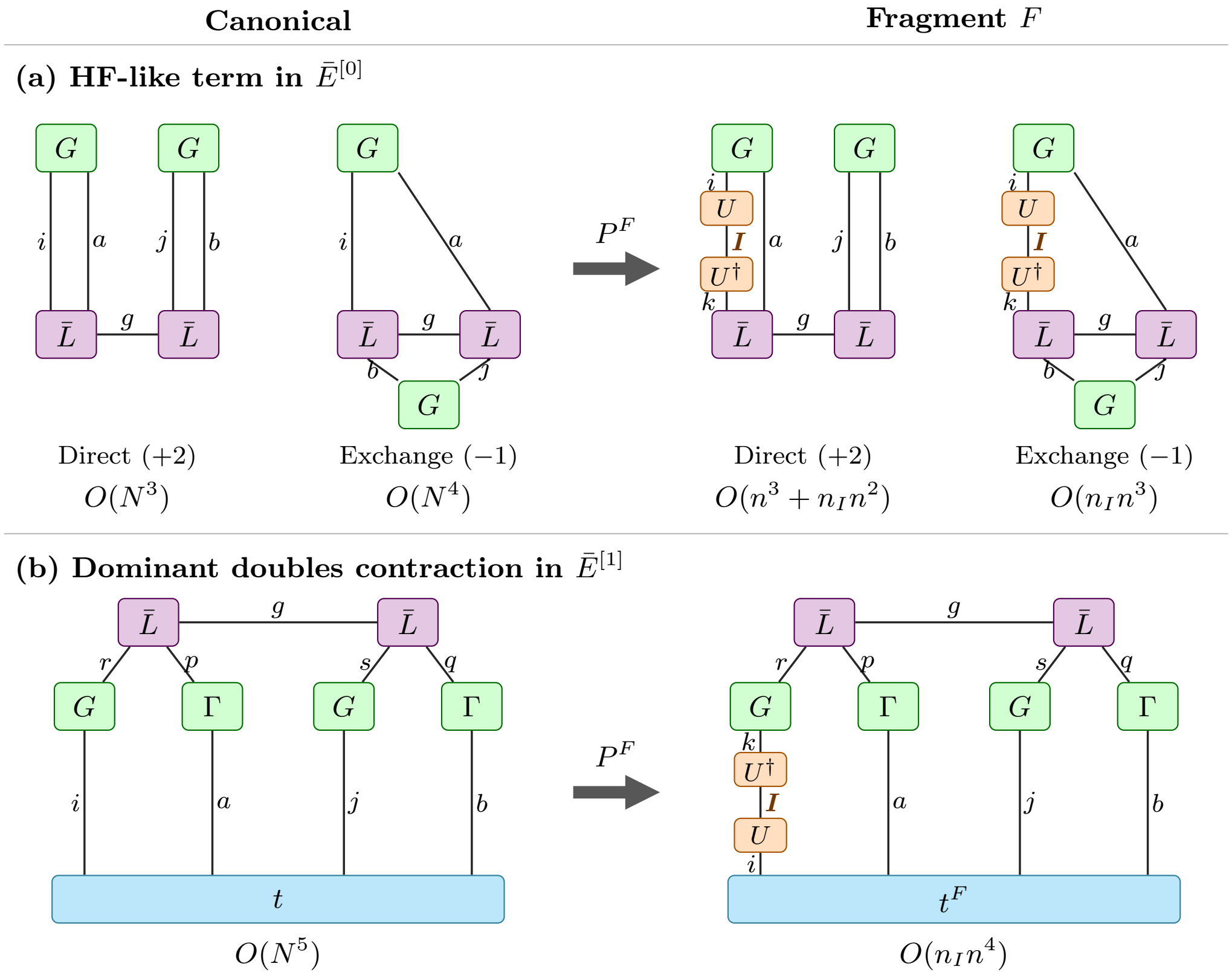
\begin{figure*}[t]
    \centering
    \begin{tikzpicture}[
  tensor/.style={draw,rounded corners=2pt,minimum width=6.6mm,
    minimum height=5.2mm,inner sep=1pt,font=\small},
  chol/.style={tensor,fill=violet!22,draw=violet!65!black},
  green/.style={tensor,fill=green!18,draw=green!42!black},
  doubles/.style={tensor,fill=cyan!24,draw=cyan!55!black,minimum width=4.95cm},
  proj/.style={tensor,fill=orange!25,draw=orange!65!black,minimum width=5.7mm,
    minimum height=3.7mm,font=\footnotesize},
  line/.style={draw=black!85,line width=.65pt},
  idx/.style={font=\footnotesize,inner sep=1pt},
  rowtitle/.style={anchor=west,font=\small\bfseries},
  columnhead/.style={font=\small\bfseries},
  under/.style={font=\footnotesize}
]
\newcommand{\iaobridge}[4]{%
  \node[proj] (upperU) at (#1,{#2+.36}) {$#3$};
  \node[proj] (lowerU) at (#1,{#2-.36}) {$#4$};
  \draw[line] (upperU) -- node[idx,right,text=orange!45!black] {$\boldsymbol I$} (lowerU);
}
\newcommand{\projectarrow}[1]{\begin{scope}[shift={(0,#1)}]
  \fill[black!66] (-.47,-.068) -- (.10,-.068) -- (.10,-.19) --
  (.48,0) -- (.10,.19) -- (.10,.068) -- (-.47,.068) -- cycle;
  \node[font=\small] at (0,.42) {$P^F$};
\end{scope}}
\node[columnhead] at (-3.7,3.66) {Canonical};
\node[columnhead] at (3.7,3.66) {Fragment $F$};
\draw[black!27] (-6.7,3.39) -- (6.7,3.39);
\node[rowtitle] at (-6.7,3.04) {(a) HF-like term in $\bar E^{[0]}$};
\projectarrow{.94}

\foreach \shiftx/\isfrag in {-3.7/0,3.7/1}{
  \begin{scope}[xshift=\shiftx cm]
  \foreach \dx/\exchange in {-1.65/0,1.65/1}{
    \begin{scope}[xshift=\dx cm]
      \node[green] (G1) at (-.67,2.26) {$G$};
      \node[chol] (L1) at (-.67,.22) {$\bar L$};
      \node[chol] (L2) at (.67,.22) {$\bar L$};
      \draw[line] (L1) -- node[idx,above] {$g$} (L2);
      \coordinate (Gleg) at ([xshift=-1.7mm]G1.south);
      \coordinate (Lleg) at ([xshift=-1.7mm]L1.north);
      \ifnum\isfrag=1
        \iaobridge{-.84}{1.24}{U}{U^\dagger}
        \draw[line] (Gleg) -- node[idx,left,xshift=-2pt] {$i$} (upperU);
        \draw[line] (lowerU) -- node[idx,left,xshift=-2pt] {$k$} (Lleg);
      \else
        \draw[line] (Gleg) -- node[idx,left] {$i$} (Lleg);
      \fi
      \ifnum\exchange=0
        \node[green] (G2) at (.67,2.26) {$G$};
        \draw[line] ([xshift=2.4mm]G1.south) -- node[idx,right] {$a$} ([xshift=2.4mm]L1.north);
        \draw[line] ([xshift=-1.7mm]G2.south) -- node[idx,left] {$j$} ([xshift=-1.7mm]L2.north);
        \draw[line] ([xshift=1.7mm]G2.south) -- node[idx,right] {$b$} ([xshift=1.7mm]L2.north);
        \node[under] at (0,-1.12) {Direct $(+2)$};
        \node at (0,-1.57) {\ifnum\isfrag=1 $O(n^3+n_I n^2)$\else $O(N^3)$\fi};
      \else
        \node[green] (G2) at (0,-.55) {$G$};
        \draw[line] (G1.south east) -- node[idx,right] {$a$} (L2.north);
        \draw[line] (L1.south) -- node[idx,left] {$b$} (G2.north west);
        \draw[line] (L2.south) -- node[idx,right] {$j$} (G2.north east);
        \node[under] at (0,-1.12) {Exchange $(-1)$};
        \node at (0,-1.57) {\ifnum\isfrag=1 $O(n_I n^3)$\else $O(N^4)$\fi};
      \fi
    \end{scope}
  }
  \end{scope}
}
\draw[black!27] (-6.7,-1.96) -- (6.7,-1.96);
\node[rowtitle] at (-6.7,-2.33) {(b) Dominant doubles contraction in $\bar E^{[1]}$};
\projectarrow{-4.79}
\foreach \shiftx/\isfrag in {-3.7/0,3.7/1}{
  \begin{scope}[shift={(\shiftx,-2.93)}]
    \node[chol] (L1) at (-1.42,0) {$\bar L$};
    \node[chol] (L2) at (1.42,0) {$\bar L$};
    \draw[line] (L1) -- node[idx,above] {$g$} (L2);
    \foreach \x/\name/\symbol/\parent/\edgeindex/\side in
      {-2.12/G1/G/L1/r/left,-.72/Ga/\Gamma/L1/p/right,
        .72/G2/G/L2/s/left,2.12/Gb/\Gamma/L2/q/right}{
      \node[green] (\name) at (\x,-.92) {$\symbol$};
      \draw[line] (\parent) -- node[idx,\side] {$\edgeindex$} (\name);
    }
    \ifnum\isfrag=1
      \node[doubles] (T) at (0,-3.03) {$t^F$};
      \iaobridge{-2.12}{-1.97}{U^\dagger}{U}
      \draw[line] (G1) -- node[idx,left] {$k$} (upperU);
      \draw[line] (lowerU) -- node[idx,left] {$i$} (lowerU |- T.north);
      \node at (0,-3.63) {$O(n_I n^4)$};
    \else
      \node[doubles] (T) at (0,-3.03) {$t$};
      \draw[line] (G1) -- node[idx,left] {$i$} (G1 |- T.north);
      \node at (0,-3.63) {$O(N^5)$};
    \fi
    \foreach \name/\edgeindex in {Ga/a,G2/j,Gb/b}
      \draw[line] (\name) -- node[idx,right] {$\edgeindex$} (\name |- T.north);
  \end{scope}
}
\end{tikzpicture}
    \caption{ (a) The direct and exchange diagrams occur in AFQMC/HF and, with the transformed walker and integrals, in $\bar E^{[0]}$ [Eq.~\eqref{eq:ept02_loc}]. (b) The most expensive doubles diagram in $\bar E^{[1]}$. In each row the two $U$ factors insert $P^F_{ik}=\sum_{I\in F}U_{iI}U^\dagger_{Ik}$ on the indicated leg. Costs are per walker with projected integrals and amplitudes prepared in advance. $N$ is the canonical orbital count, $n$ the LIS orbital count, and $n_I$ the number of IAOs on fragment $F$. The diagrams use transformed Cholesky factors $\bar L$ and $\Gamma_{pa}=G_{pa}-\delta_{pa}$.}
    \label{fig:contraction}
\end{figure*}

The Wick expansion of Eq.~\eqref{eq:ebar_mn} contains several diagrams (see also Ref.~\citenum{mahajan2022selected}). The detailed derivation and the complete fragment energy expressions are given in Sec.~S1 of the supplementary material; here we only outline the main steps. Figure~\ref{fig:contraction} illustrates the fragment partition for both the HF-like two-electron term in $\bar E^{[0]}$ and the most expensive doubles contraction in $\bar E^{[1]}$. Both use the same occupied-index projection as the CCSD energy in Eq.~\eqref{eq:lnocc_orb_raw}. In fragment expressions, $I$ runs over the IAOs assigned to $F$, and all other orbital indices run over the occupied or virtual orbitals of the LIS $A_F$.

For the HF-like term, the AFQMC/HF result of Kurian and co-workers~\cite{kurian2023toward} follows from the CCSD expression by replacing $\tau_{iajb}$ with $G_{ia}G_{jb}$. Here we evaluate the same diagram with the transformed walker and integrals. With $G_{pq}=\braket{\Psi_0|a_p^\dagger a_q|\bar\phi}/\braket{\Psi_0|\bar\phi}$ denoting the mixed Green's function in either spin sector, the HF-like contribution to $\bar E^F_{0,1}(\phi)$ is
\begin{equation}
 \sum_{I\in F}\sum_{jab}
 G_{Ia}G_{jb}(2\bar v_{Iajb}-\bar v_{Ibja}).
 \label{eq:ept02_loc}
\end{equation}
Here $G_{Ia}=\sum_i U_{iI}G_{ia}$ and $\bar v_{Iajb}=\sum_k U^\dagger_{Ik}\bar v_{kajb}$. The full zeroth-order estimator also includes the reference expectation $\braket{\Psi_0|\bar H|\Psi_0}$ and the singles term $2\sum_{ia}\bar f_{ia}G_{ia}$, where $\bar f$ is the Fock matrix formed from the transformed integrals. The singles term survives because $\Psi_0$ is stationary for $H$ but, in general, not for $\bar H$.

Figure~\ref{fig:contraction}(b) shows the computationally dominant contraction between $T_2^\dagger$ and the two-electron part of $\bar H$ in $\bar E^F_{1,1}(\phi)$. Its per-walker cost is $O(N^5)$ in the canonical calculation and $O(n_I n^4)$ for a fragment with $n$ orbitals in its LIS and $n_I$ IAOs. The full expression of $\bar E^F_{1,1}(\phi)$ is given in Eq.~(S20) of the supplementary material, and the optimal contraction order is described in Ref.~\citenum{mahajan2022selected}.

Combining the fragment contributions to Eq.~\eqref{eq:ept2_terms} and omitting the HF reference energy at zeroth order, the LNO-AFQMC/pt2CCSD fragment energy is
\begin{equation}
    E^F_{\text{PT2}} = \bar{E}^{[0],F} + \bar{E}^{[1],F}, \label{eq:lnoafqmc_frag}
\end{equation}
where
\begin{equation}
\begin{split}
    \bar{E}^{[0],F} = & \frac{\sum_{\phi} w'_{\phi} \bar{E}^{F}_{0,1}(\phi)}{\sum_{\phi }w'_{\phi}},\\
    \bar{E}^{[1],F} = & \frac{\sum_{\phi} w'_{\phi} \bar{E}^{F}_{1,1}(\phi)}{\sum_{\phi }w'_{\phi}} \\
    & - \frac{\sum_{\phi}w'_{\phi} \bar{E}^{F}_{1,0}(\phi)}{\sum_{\phi}w'_{\phi}} \frac{\sum_{\phi}w'_{\phi} \bar{E}^{A_F}_{0,1}(\phi)}{\sum_{\phi }w'_{\phi}}.
\end{split} \label{eq:lnoafqmc_frag_terms}
\end{equation}
Here $w'_\phi$ is the modified weight of Eq.~\eqref{eq:ept2_terms}, $\bar E^F_{n,m}(\phi)$ is the fragment-projected part of $\bar E_{n,m}(\phi)$, and the walkers are propagated in the LIS $A_F$. In the first-order subtraction, the fragment projector acts only on $\bar E_{1,0}$; the accompanying $\bar{E}^{A_F}_{0,1}(\phi)$ is $\bar{E}_{0,1}(\phi)$ evaluated over the entire LIS $A_F$. The total correlation energy is $E_{\text{corr}} \simeq \sum_F E^F_{\text{PT2}}$, which becomes exact as the LNO thresholds approach zero. The expression for each term is given in Sec.~S1.3 of the supplementary material.

\subsection{Computational Scaling}
\label{sec:disc}

In canonical AFQMC/pt2CCSD, the energy estimator contains a sum over pairs of distinct non-interacting subsystems $a$ and $b$ [see Eqs.~(43) and (44) of Ref.~\citenum{zhang2026size}],
\begin{equation}
    \sum_{a\neq b}\frac{\braket{\Psi^a_0|\hat{T}^{a\dagger}|\Psi^a}}{\braket{\Psi^a_0|\Psi^a}} \frac{\braket{\Psi^b_0|\hat{H}^b|\Psi^b}}{\braket{\Psi^b_0|\Psi^b}}.
\end{equation}
Fluctuations of this sum give rise to a variance that grows quadratically with the number of subsystems. With the LNO partitioning, each fragment is evaluated within its own LIS, which belongs to a single subsystem, and the fragment energy estimator thus contains no such cross terms.

Following the scaling analysis of Kurian and co-workers for LNO-AFQMC/HF~\cite{kurian2023toward}, we first consider the cost of one sampling step and then the number of steps required for a given precision. The dominant local energy contraction costs $O(N^5)$ per walker in canonical AFQMC/pt2CCSD and $O(n_I n^4)$ for a single fragment [Fig.~\ref{fig:contraction}(b)]. For comparable fragments with bounded LIS size $n$, fixed fragment IAO count $n_I$, and fixed walker population, the work per step (propagation and local energy evaluation) across all $N_F$ fragments grows linearly with $N_F$.

Let $E_F$ be the energy estimated from $M$ effectively independent samples of fragment $F$, $\sigma_F^2$ be its single-sample variance, and $E_{\rm tot} = \sum_F E_F$ be the estimate of the total energy. Since the fragments are sampled independently, the total variance is
\begin{equation}
    \operatorname{Var}(E_{\rm tot})
    = \sum_F \operatorname{Var}(E_F)
    = \frac{N_F\bar\sigma^2}{M},
    \label{eq:fragment_sampling_variance}
\end{equation}
where $\bar\sigma^2=N_F^{-1}\sum_F\sigma_F^2$. For comparable single-sample variances, Eq.~\eqref{eq:fragment_sampling_variance} gives a standard error in the total energy proportional to $\sqrt{N_F/M}$. Holding this error fixed requires $M\propto N_F$ samples per fragment, so the total sampling work grows as $N_F^2$. Holding the error per electron fixed instead allows the total error to grow in proportion to $N_F$, since the electron count is proportional to $N_F$ for comparable fragments. The required sampling length then decreases as $M\propto 1/N_F$, giving a total production sampling budget $N_F M$ independent of system size. This estimate applies while each fragment trajectory can be shortened. Equilibrating a separate run for every fragment still entails work proportional to $N_F$.

\section{Numerical Results}
\label{sec:result}
This section presents numerical results supporting the efficiency of LNO-AFQMC/pt2CCSD. In Sec.~\ref{sec:water-main}, we study the convergence of the total energy of a (H$_2$O)$_{17}$ cluster with the LNO threshold and compare the computational cost with that of the canonical calculation. In Sec.~\ref{sec:fehydro-main}, we compute the singlet--quintet splitting of Fe(H$_2$O)$_6^{2+}$ as a test on a transition-metal complex with spin-unrestricted orbitals. In Sec.~\ref{sec:isol24-main}, we benchmark the total and the isomerization energies of 11 reactions of the ISOL24 data set against canonical AFQMC/pt2CCSD. Finally, in Sec.~\ref{sec:mol5a-main}, we apply the method to the iron disilylhydrazido complex \textbf{5a} of Bhutto and co-workers and its transition state and compute their quintet--triplet splittings and the barrier of the phenyl migration.

All the LNO-AFQMC/pt2CCSD calculations in this work use the HF determinant as the guiding wavefunction of the phaseless approximation. For some systems, transition-metal complexes in particular, a CISD guiding wavefunction gives more accurate energies~\cite{zhang2026size}. However, CISD-guided AFQMC/pt2CCSD is not size extensive: its local energy is not additively separable and the weights are not product separable for non-interacting subsystems. Due to the lack of size extensivity, the sum of the fragment energies reproduces the canonical energy only at impractically tight LNO thresholds. We therefore present only HF-guided LNO-AFQMC/pt2CCSD results here; the CISD guide is discussed further in Sec.~S2 of the supplementary material.

Throughout this work, $\xi$ denotes the LNO threshold on the virtual LIS, and the threshold on the occupied LIS is set to $10\xi$ by default. The $\Delta_{\text{MP2}}$ correction to the LNO result is defined as the difference between the canonical and the LNO-truncated MP2 correlation energies evaluated at each threshold
\begin{equation}
    \Delta_{\text{MP2}}(\xi) = E_{\text{MP2}} - E_{\text{LNO-MP2}}(\xi), \label{eq:dmp2}
\end{equation}
which measures the correlation energy outside the LIS at the MP2 level. Adding it to the LNO results as a correction speeds up the energy convergence at no additional cost~\cite{ye2024periodic}. We also found that a linear extrapolation of the LNO-AFQMC/pt2CCSD energies against $\Delta_{\text{MP2}}$ gives an energy at $\Delta_{\text{MP2}} = 0$ (EXT) that agrees well with the canonical references for the systems tested in this work. This is analogous to the extrapolation against the perturbative correction used in selected CI methods~\cite{holmes2016heat, sharma2017semistochastic}. More details of the extrapolation are given in Sec.~S3.2 of the supplementary material.

All calculations (mean-field, MP2, CCSD, and AFQMC) use density fitting~\cite{whitten1973coulombic, weigend2002fully} to reduce the memory cost of the two-electron integrals, and IAOs~\cite{knizia2013intrinsic} are used as the local orbitals throughout. The mean-field, MP2, and CCSD calculations were performed with \textsc{PySCF}~\cite{sun2020recent}. The LNO-CCSD calculations were performed using Ye's PySCF-Forge~\cite{ye2024periodic}, and the AFQMC calculations with our JAX-based code \textsc{trot}, which implements AFQMC/pt2CCSD as described in Ref.~\citenum{zhang2026size}.

\subsection{(H$_2$O)$_{17}$ Cluster}
\label{sec:water-main}

We first test LNO-AFQMC/pt2CCSD on a spherical cluster of 17 water molecules, whose geometry is taken from Ref.~\citenum{yoo2010high}. The system has 408 AOs in the cc-pVDZ basis set~\cite{dunning1989gaussian}, and the spin-restricted HF (RHF) determinant is used as the reference. The $1s$ core orbitals of the oxygen atoms are frozen in the post-HF calculations, leaving 136 correlated electrons in 391 orbitals. In the LNO calculations, each water molecule forms one fragment, and the energies are computed at five thresholds from $\xi = 3\times10^{-5}$ to $3\times10^{-7}$.

\begin{table}[h]
    \centering
    \setlength{\tabcolsep}{6pt}
    \begin{tabular}{cccc}
        \hline\hline
        $\xi$ & LIS & LNO & LNO+$\Delta_{\text{MP2}}$ \\
        \hline
        $3\times10^{-5}$ &  54 & $-3.6786(4)$ & $-3.7692(4)$ \\
        $1\times10^{-5}$ &  86 & $-3.7327(6)$ & $-3.7731(6)$ \\
        $3\times10^{-6}$ & 142 & $-3.7529(4)$ & $-3.7727(4)$ \\
        $1\times10^{-6}$ & 209 & $-3.7627(4)$ & $-3.7738(4)$ \\
        $3\times10^{-7}$ & 251 & $-3.7714(4)$ & $-3.7752(4)$ \\
        \hline
        EXT       &     & \multicolumn{2}{c}{$-3.7747(3)$} \\
        Canonical & 391 & \multicolumn{2}{c}{$-3.7747(7)$} \\
        \hline\hline
    \end{tabular}
    \caption{(H$_2$O)$_{17}$ cluster in the cc-pVDZ basis set: LNO-AFQMC/pt2CCSD correlation energy (in $E_h$) at each LNO threshold $\xi$, without (LNO) and with (LNO+$\Delta_{\text{MP2}}$) the $\Delta_{\text{MP2}}$ correction. LIS is the number of orbitals in the largest local interacting space. EXT is the energy linearly extrapolated over the five thresholds. Numbers in parentheses are one standard deviation of the stochastic error on the last digit.}
    \label{tab:water}
\end{table}

Table~\ref{tab:water} lists the LNO-AFQMC/pt2CCSD correlation energies together with the canonical result. The uncorrected LNO energy has an error of $96.2$~m$E_h$ at $\xi = 3\times10^{-5}$ and $3.4$~m$E_h$ at $\xi = 3\times10^{-7}$. The $\Delta_{\text{MP2}}$ correction greatly accelerates the convergence of the LNO results: the corrected energy is within chemical accuracy (1~kcal/mol $\approx 1.6$~m$E_h$) of the reference from $\xi = 10^{-6}$ onward, where the largest LIS contains $53\%$ of the correlated orbitals. The energy extrapolated from the five LNO results (EXT) agrees with the reference within the stochastic error. On four NVIDIA A100 GPUs, the LNO calculation at $\xi = 10^{-6}$ took $1.4$~h in total, whereas the canonical calculation took $6.8$~h and has a larger stochastic error.

\subsection{Spin Splitting of Fe(H$_2$O)$_6^{2+}$}
\label{sec:fehydro-main}

Transition-metal complexes are a demanding test for correlated methods, and AFQMC has previously been shown to describe 3$d$ systems accurately~\cite{shee2019achieving,zhang2026size}. They also provide a stringent test for a local correlation method, because the LIS centered on the metal is likely to be considerably larger than that of a main-group fragment and dominates the cost of the calculation.

Here, we take the hexaaquairon(II) complex Fe(H$_2$O)$_6^{2+}$ and compute the splitting between its high-spin quintet ground state and the low-spin singlet state, $\Delta E_{S-Q} = E(S=0) - E(S=2)$. Scalar relativistic effects are included through the spin-free exact two-component (X2C) Hamiltonian~\cite{dyall2001interfacing}. We use the cc-pwCVTZ-DK basis set on Fe~\cite{balabanov2005systematically} and the cc-pVDZ-DK basis set on O and H~\cite{dunning1989gaussian,deJong2001parallel}. The chemical cores (Fe $1s2s2p$ and O $1s$) are frozen in the correlated calculations, leaving 62 correlated electrons in 235 orbitals. Both states use UHF references. In the LNO calculations, the Fe atom and each water molecule form one fragment.

\begin{figure}[h]
    \centering
    \includegraphics[width=0.48\textwidth]{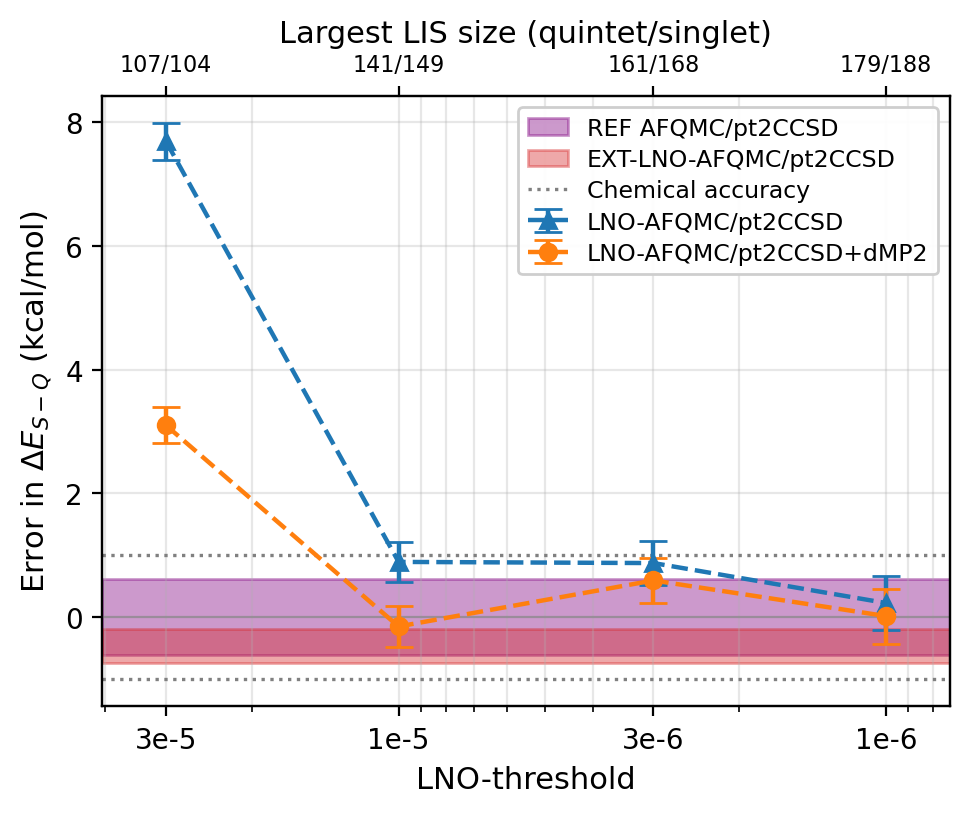}
    \caption{Fe(H$_2$O)$_6^{2+}$: error of the singlet--quintet splitting $\Delta E_{S-Q} = E(S=0) - E(S=2)$ as a function of the LNO threshold. The $y$ axis is the difference between the LNO and the canonical AFQMC/pt2CCSD spin splittings. Blue triangles and orange circles are the LNO results without and with the $\Delta_{\text{MP2}}$ correction; the purple band is the stochastic error of the canonical reference; the red band is the error of the extrapolated spin splitting. The dotted horizontal lines indicate chemical accuracy. The top axis gives the size of the largest LIS for the quintet and the singlet. Error bars and band widths are one standard deviation. The two spin states are shown separately in Fig.~S5 of the supplementary material.}
    \label{fig:fehydro}
\end{figure}

Figure~\ref{fig:fehydro} shows the error of the LNO-AFQMC/pt2CCSD spin splitting with respect to the canonical reference. The energy difference converges much faster than the absolute energy of either spin state (Fig.~S5 of the supplementary material). Both the uncorrected and the $\Delta_{\text{MP2}}$-corrected LNO results are within chemical accuracy of the reference from $\xi = 10^{-5}$ onward, where the largest LIS contains 141 and 149 orbitals for the quintet and the singlet, respectively. The energies of both spin states at each LNO threshold and their extrapolations are given in Sec.~S4 of the supplementary material.

\subsection{A Subset of the ISOL24 Data Set}
\label{sec:isol24-main}

The ISOL24 set collects isomerization reactions of large organic molecules~\cite{huenerbein2010effects}. We take the 11 smallest reactions of the set (reactions 2, 3, 5, 9, 10, 13, 14, 15, 20, 23 and 24), for which the canonical calculations are affordable. These 22 molecules contain 12 to 19 heavy atoms, 92 to 154 electrons, and 228 to 435 AOs in the cc-pVDZ basis set~\cite{dunning1989gaussian,woon1993gaussian}. The molecules of reactions 23 and 24 are singly charged cations, and all the others are neutral. The structures are taken from Ref.~\citenum{huenerbein2010effects}. The reference determinant is RHF when it is stable and UHF otherwise (Tab.~S5 of the supplementary material). Chemical cores are frozen in every post-HF calculation. In the LNO calculations, each heavy atom together with the hydrogen atoms bonded to it forms one fragment, and the thresholds are $\xi = 10^{-5}$, $3\times10^{-6}$ and $10^{-6}$.

\begin{table}[h]
    \centering
    \setlength{\tabcolsep}{6pt}
    \begin{tabular}{cccc}
        \hline\hline
        $\xi$ & LNO & LNO+$\Delta_{\text{MP2}}$ & $\sigma$ \\
        \hline
        \multicolumn{4}{c}{Total energies, 22 molecules (m$E_h$)} \\
        \hline
        $1\times10^{-5}$ & 14.27 & 1.67 & 0.99 \\
        $3\times10^{-6}$ & 4.70  & 1.07 & 1.01 \\
        $1\times10^{-6}$ & 1.98  & 1.06 & 1.03 \\
        EXT              & 0.95  & --   & 0.99 \\
        \hline
        \multicolumn{4}{c}{Isomerization energies, 11 reactions (kcal/mol)} \\
        \hline
        $1\times10^{-5}$ & 1.31 & 1.03 & 0.88 \\
        $3\times10^{-6}$ & 0.82 & 0.73 & 0.90 \\
        $1\times10^{-6}$ & 0.83 & 0.84 & 0.91 \\
        EXT              & 0.69 & --   & 0.88 \\
        \hline\hline
    \end{tabular}
    \caption{Root-mean-square deviation of LNO-AFQMC/pt2CCSD from the canonical AFQMC/pt2CCSD over the subset of the ISOL24 data set (cc-pVDZ), without (LNO) and with (LNO+$\Delta_{\text{MP2}}$) the $\Delta_{\text{MP2}}$ correction. EXT is the linear extrapolation against $\Delta_{\text{MP2}}$ over the three thresholds. $\sigma$ is the root-mean-square stochastic error of the deviations, with the LNO and the canonical errors added in quadrature.}
    \label{tab:isol24}
\end{table}

The root-mean-square deviations (RMSDs) of the LNO-AFQMC/pt2CCSD energies from the canonical results are listed in Tab.~\ref{tab:isol24}, and the results of the individual molecules and reactions are given in Sec.~S5 of the supplementary material. For the total energies of the 22 molecules, the RMSD of the uncorrected LNO energy decreases from $14.3$ to $2.0$~m$E_h$ between $\xi = 10^{-5}$ and $10^{-6}$. The $\Delta_{\text{MP2}}$ correction removes most of the error at every threshold: the RMSD decreases from $1.67$ to $1.06$~m$E_h$ and is within two standard deviations of the stochastic error at every threshold. The extrapolated energies also agree well with the canonical ones, with an RMSD of $0.95$~m$E_h$.

As for the spin splitting of Fe(H$_2$O)$_6^{2+}$, the cancellation of the LNO truncation error between the educt and the product improves the convergence of the isomerization energy. Without any correction, the RMSD is about $1.3$~kcal/mol at $\xi = 10^{-5}$ and $0.8$~kcal/mol at the two tighter thresholds; with the $\Delta_{\text{MP2}}$ correction, it is $1.0$, $0.7$ and $0.8$~kcal/mol, and the RMSD of the extrapolated energies is $0.7$~kcal/mol. From $\xi = 3\times10^{-6}$ onward all of these values are below chemical accuracy and below the stochastic error of the comparison ($0.9$~kcal/mol), so the remaining deviations cannot be distinguished from statistical noise.

\subsection{Molecule 5a of Bhutto and Co-workers' Experiment}
\label{sec:mol5a-main}

\begin{figure*}[t]
    \centering
    \resizebox{0.96\textwidth}{!}{\begin{tikzpicture}[x=.78cm,y=.78cm,line width=.72pt,line cap=round,line join=round,
  atom/.style={inner sep=.4pt,outer sep=0pt,fill=white,font=\sffamily\bfseries\small},
  nitrogen/.style={atom,text=blue!60!black}, iron/.style={atom,text=red!55!black},
  silyl/.style={atom,font=\sffamily\small,anchor=west},partial/.style={dash pattern=on 1.4pt off 1.5pt}]
\def\support{
  \foreach \sign in {-1,1}{
    \begin{scope}[yscale=\sign]
      \draw (0,0)--(-.88,.56)--(-1.59,.56)--(-1.96,0);
      \draw (-1.59,.56)--(-1.78,.92);
      \draw (-.88,.56)--(-.81,1.12);
      \begin{scope}[shift={(-.81,1.68)}]
        \draw (-90:.56) -- (-30:.56) -- (30:.56) -- (90:.56) --
              (150:.56) -- (210:.56) -- cycle;
        \foreach \ang in {-90,30,150}{\draw (\ang:.453)--({\ang+60}:.453);}
        \foreach \side in {-1,1}{
          \begin{scope}[xscale=\side]
            \draw (.485,-.28)--(.92,-.37)--(1.14,-.05);
            \draw (.92,-.37)--(1.10,-.69);
          \end{scope}
        }
      \end{scope}
    \end{scope}
    \node[atom] at (-.88,{\sign*.56}) {N};
  }
  \draw (-1.03,.39).. controls (-1.94,.44) and (-1.94,-.44)..(-1.03,-.39);
}
\def\phenyl#1#2{
  \begin{scope}[shift={(#1,#2)},rotate=10]
    \draw (90:.54)--(30:.54)--(-30:.54)--(-90:.54)--(-150:.54)--(150:.54)--cycle;
    \foreach \ang in {30,-90,150}{\draw (\ang:.434)--({\ang+60}:.434);}
  \end{scope}
}
\foreach \state/\offset/\cx/\cy in {1/0/.96/-1.46,2/7.72/.96/-1.46,3/15.44/1.71/-1.44}{
  \begin{scope}[shift={(\offset,0)}]
    \support
    \draw (1.20,.06)--(1.77,.58);
    \draw (1.77,.58)--(1.80,1.08);
    \node[silyl,anchor=south] at (1.80,1.08) {SiMe$_3$};
    \draw (1.77,.58)--(2.23,.46);
    \node[silyl] at (2.23,.46) {SiMe$_3$};
    \coordinate (ipso) at ({\cx-.54*sin(10)},{\cy+.54*cos(10)});
    \ifnum\state=1
      \draw (.19,-.08)--(ipso);
      \foreach \y in {-.10,0,.10}{\draw (.45,\y)--(1.08,{\y+.07});}
      \node[iron] at (.05,.00) {Fe$^{\mathrm{IV}}$};
    \fi
    \ifnum\state=2
      \draw (.17,.02)--(1.12,.07);
      \draw[partial] (.22,.13)--(1.09,.18);
      \draw[partial] (.09,-.14)--(ipso)--(1.14,-.09);
      \node[iron] at (0,0) {Fe};
      \draw (-2.00,-2.45)--(-2.16,-2.45)--(-2.16,2.45)--(-2.00,2.45);
      \draw (3.48,-2.45)--(3.64,-2.45)--(3.64,2.45)--(3.48,2.45);
      \node[inner sep=0pt,anchor=south west] at (3.66,2.32) {$\ddagger$};
    \fi
    \ifnum\state=3
      \draw (.18,0)--(1.12,.06);
      \draw (1.20,.06)--(ipso);
      \node[iron] at (0,0) {Fe$^{\mathrm{II}}$};
    \fi
    \phenyl{\cx}{\cy}
    \node[nitrogen] at (1.20,.06) {N};
    \node[nitrogen] at (1.77,.58) {N};
  \end{scope}
}
\foreach \x in {3.80,11.52}{
  \draw[->,>=stealth,line width=1pt] (\x,0)--({\x+1.20},0);
}
\foreach \x/\labeltext in {.58/5a,8.30/TS,16.02/6a}{
  \node[font=\sffamily\bfseries\normalsize] at (\x,-2.78) {\labeltext};
}
\end{tikzpicture}}
    \caption{Phenyl migration from iron in \textbf{5a} to the proximal nitrogen in \textbf{6a}. The bracketed transition structure shows the breaking Fe--C$_{ipso}$ and forming N--C$_{ipso}$ bonds as dashed lines. The Fe--C and N--C distances are 2.16 and 1.88~\AA{} in the triplet TS and 2.20 and 1.98~\AA{} in the quintet TS, respectively (Sec.~S6 of the supplementary material). Structures are drawn schematically following Fig.~6 of Ref.~\citenum{bhutto2023mechanism}.}
    \label{fig:phenyl-migration}
\end{figure*}
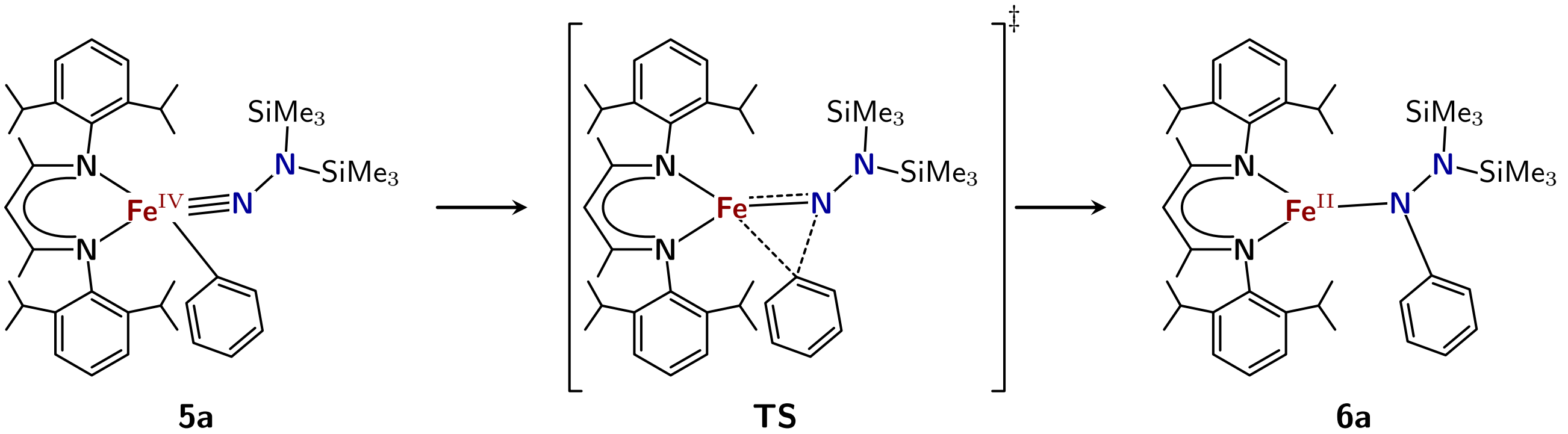

Bhutto \textit{et al.}~\cite{bhutto2023mechanism} isolated the formally iron(IV) disilylhydrazido complex LFe(Ph)[NN(SiMe$_3$)$_2$] (L = a bulky $\beta$-diketiminate), compound \textbf{5a} in their work, an intermediate that precedes N--C bond formation in the N$_2$ functionalization process. The phenyl group then migrates from iron to the proximal hydrazido nitrogen through the transition state \textbf{TS}, giving the iron(II) product \textbf{6a} (Fig.~\ref{fig:phenyl-migration}). From the crystallographic bond metrics and the M\"ossbauer parameters compared with B3LYP values, they assigned a triplet ($S=1$) ground state to \textbf{5a}~\cite{bhutto2023mechanism}. However, B3LYP itself places the quintet 2~kcal/mol below the triplet and DLPNO-CCSD(T)~\cite{riplinger2013efficient} places it 16~kcal/mol below.

\begin{figure*}[t]
    \centering
    \includegraphics[width=0.98\textwidth]{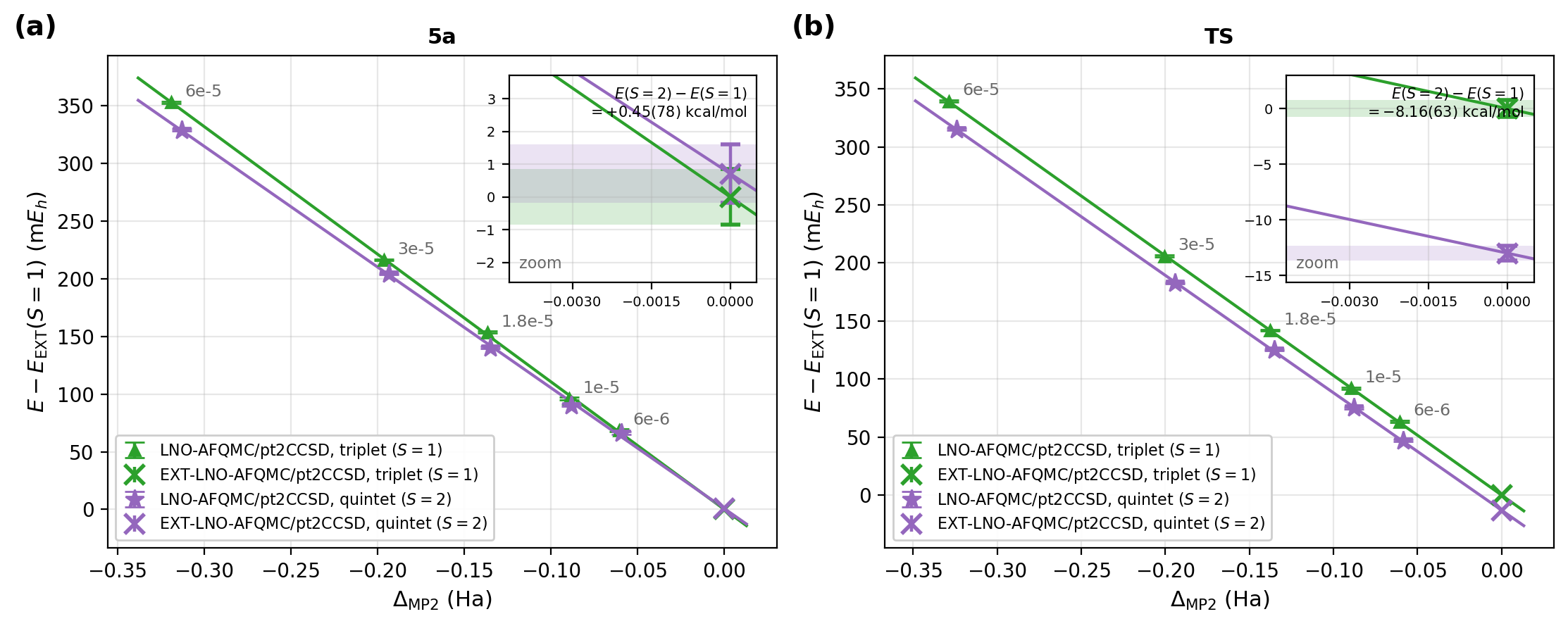}
    \caption{Extrapolation of the LNO-AFQMC/pt2CCSD energy against the $\Delta_{\text{MP2}}$ correction of the triplet (green triangles) and the quintet (purple stars) state of (a) compound \textbf{5a} of Bhutto and co-workers~\cite{bhutto2023mechanism} and (b) the transition state \textbf{TS}. Each point is labeled with its LNO threshold. The lines are weighted linear fits and the crosses are their intercepts at $\Delta_{\text{MP2}} = 0$, i.e.\ the extrapolated energies. All energies are given relative to the extrapolated triplet energy. The inset magnifies the region around $\Delta_{\text{MP2}} = 0$, where the shaded bands are the uncertainties of the two intercepts; error bars and bands are one standard deviation. The quintet--triplet splitting as a function of the LNO threshold is shown in Fig.~S7 of the supplementary material, and the energies and the splittings at each threshold are listed in Tabs.~S9 and S10.}
    \label{fig:mol5a}
\end{figure*}

Compound \textbf{5a} and \textbf{TS} each contain 112 atoms and 272 correlated electrons; their geometries are taken from Ref.~\citenum{bhutto2023mechanism}. Each system has 1088 orbitals in the basis set we use (cc-pwCVTZ-DK on Fe, cc-pVDZ-DK elsewhere). Although recent algorithmic advances have made it possible for AFQMC to treat systems with about 1500 orbitals, the underlying $O(N^6)$ cost of unrestricted CCSD is still a computational bottleneck. The spin-free X2C Hamiltonian~\cite{dyall2001interfacing} is used to include scalar relativistic effects. All post-HF calculations are based on UHF solutions with the chemical core electrons frozen. For each of the four states the LNO-AFQMC/pt2CCSD energy is computed at five thresholds from $\xi=6\times10^{-5}$ to $6\times10^{-6}$ (beyond which the largest LIS contains about 400 orbitals and LNO-CCSD becomes too expensive) and extrapolated against $\Delta_{\text{MP2}}$. Figure~\ref{fig:mol5a} shows the extrapolation of the LNO-AFQMC/pt2CCSD energies of all four states. The LNO results of all four states are linear over a range of about $300$~m$E_h$ of the $\Delta_{\text{MP2}}$ correction. The energies at each threshold and the fits are given in Sec.~S6 of the supplementary material.

Table~\ref{tab:mol5a} collects the extrapolated electronic energy differences $\Delta E$ and the free energy differences $\Delta G$ at 298~K and 1~atm, the latter including zero-point, thermal and quasi-RRHO~\cite{grimme2012supramolecular} entropic corrections obtained at the DFT/B3LYP level~\cite{becke1993density, lee1988development, stephens1994ab} (Sec.~S6.3 of the supplementary material). For \textbf{5a}, LNO-AFQMC/pt2CCSD predicts that the two spin states are degenerate to within 1~kcal/mol: $\Delta E = E(^5\mathbf{5a}) - E(^3\mathbf{5a}) = +0.4(8)$~kcal/mol, and with thermal corrections, $\Delta G = -0.5(8)$~kcal/mol. It is also worth mentioning that the experimental assignment of a triplet ground state to \textbf{5a} is not definitive. On the computational side, resolving these two states at the $2\sigma$ level would require about an order of magnitude more sampling and possibly the inclusion of spin--orbit coupling, which is beyond the scope of this work. Nevertheless, compared with the 16~kcal/mol gap of DLPNO-CCSD(T), our result is much closer to the experimental assignment. For the transition state, both LNO-AFQMC/pt2CCSD, $\Delta G = -9.3(6)$~kcal/mol, and DLPNO-CCSD(T), $\Delta G = -14$~kcal/mol, place the quintet state lower. LNO-AFQMC/pt2CCSD predicts a free energy barrier of $23.5(7)$~kcal/mol along the quintet surface, $32.3(7)$~kcal/mol along the triplet surface, and $23.0(7)$~kcal/mol if a spin crossover from the triplet to the quintet surface is allowed.

\begin{table}[h]
    \centering
    \setlength{\tabcolsep}{4pt}
    \begin{tabular}{lcccc}
    \hline\hline
 & \multicolumn{2}{c}{This work} & \multicolumn{2}{c}{Ref.~\citenum{bhutto2023mechanism}} \\
 (kcal/mol)  & $\Delta E$ & $\Delta G$ & CCSD(T)$^{a}$ & Expt. \\
\hline
$^5\mathbf{5a} - {}^3\mathbf{5a}$            & $+0.4(8)$  & $-0.5(8)$ & $-16$ & $>0^{b}$ \\
$^5\mathbf{TS} - {}^3\mathbf{TS}$            & $-8.2(6)$  & $-9.3(6)$ & $-14$ & \\
\hline
$^3\mathbf{TS} - {}^3\mathbf{5a}$            & $31.9(7)$  & $32.3(7)$ & $17$ & \multirow{4}{*}{$23^{c}$} \\
$^5\mathbf{TS} - {}^5\mathbf{5a}$            & $23.3(7)$  & $23.5(7)$ & $19$ & \\
$^5\mathbf{TS} - {}^3\mathbf{5a}$            & $23.7(7)$  & $23.0(7)$ & $3$ & \\
$^3\mathbf{TS} - {}^5\mathbf{5a}$            & $31.4(7)$  & $32.8(7)$ & $33$ & \\
\hline\hline
    \end{tabular}
    \caption{Extrapolated LNO-AFQMC/pt2CCSD energetics of the phenyl migration in molecule \textbf{5a}: $\Delta E$, electronic energy differences; $\Delta G$, free energy differences (see Sec.~S6.3 of the supplementary material). Numbers in parentheses are one standard deviation of the stochastic error. A positive spin splitting of \textbf{5a} corresponds to a triplet ground state. $^{a}$DLPNO-CCSD(T) free energy differences, from Fig.~S54 of the supporting information of Ref.~\citenum{bhutto2023mechanism}. $^{b}$Triplet ground state indicated by comparing the experimental crystallographic and M\"ossbauer data with DFT/B3LYP results. $^{c}$Measured activation free energy $\Delta G^\ddagger$.}
    \label{tab:mol5a}
\end{table}

The LNO-AFQMC/pt2CCSD results suggest near-degenerate triplet and quintet states for \textbf{5a} and a quintet transition state. Two spin states of an iron complex that lie within a few kcal/mol of each other can form a fast thermal spin equilibrium at room temperature,~\cite{beattie1978intersystem, mcgarvey1982photochemically, beattie1988dynamics, hauser1991intersystem, gutlich1994thermal} because the spin--orbit coupling of iron is sizeable and the two minima differ little in geometry. The rate of such a spin flip is set by the minimum-energy crossing point (MECP) of the two surfaces and by the spin--orbit matrix element there,~\cite{harvey1998singlet, harvey2003understanding, harvey2014spin} and for two minima as close in energy and geometry as $^3\mathbf{5a}$ and $^5\mathbf{5a}$ (the Fe--C distances differ by 0.06~\AA), the MECP normally lies only a few kcal/mol above them. A spin flip of \textbf{5a} is therefore expected to be orders of magnitude faster than a reaction with a 23~kcal/mol barrier, so the two spin states of \textbf{5a} can remain equilibrated while the phenyl migrates. In that case the Curtin--Hammett principle applies:~\cite{seeman1983effect} the measured barrier is that of the lowest transition state relative to the equilibrated reactant.

For the free energy barrier to $^5\mathbf{TS}$ at room temperature, LNO-AFQMC/pt2CCSD gives $23.5(7)$~kcal/mol from $^5\mathbf{5a}$ and $23.0(7)$~kcal/mol from $^3\mathbf{5a}$, both of which agree with the measured activation free energy of 23~kcal/mol within the stochastic error. DLPNO-CCSD(T), in contrast, places the quintet well below the triplet for both \textbf{5a} and \textbf{TS} and therefore predicts a unique reaction pathway, from $^5\mathbf{5a}$ to $^5\mathbf{TS}$ on the quintet surface. Its barrier of 19~kcal/mol underestimates the measured value by 4~kcal/mol (Tab.~\ref{tab:mol5a}). In Sec.~S6 of the supplementary material, we give further analysis based on the DFT/B3LYP densities, natural orbitals, and bond orders. $^5\mathbf{5a}$ shows a weaker Fe--C$_{ipso}$ bond than $^3\mathbf{5a}$: it is longer (2.028 against 1.971~\AA), the Wiberg--Mayer bond order is smaller (0.47 against 0.60), and its $\sigma^*$ orbital is more populated (0.90 against 0.57 electrons). All of this suggests that the Fe--C$_{ipso}$ bond is easier to break in the quintet state, consistent with the lower barrier on the quintet surface.

\section{Conclusion}
\label{sec:conclusion}

This paper presented a local formulation of size-extensive AFQMC with perturbative CCSD trial wavefunctions, LNO-AFQMC/pt2CCSD. The method rests on two ingredients: a fragment projector built from intrinsic atomic orbitals, which partitions the AFQMC/pt2CCSD energy exactly into a sum of atomic fragment energies, and the local natural orbitals of each fragment, which compress the orbital space in which the fragment energy is evaluated. A similarity transformation of the energy expression by the CCSD singles operator is used to derive this partitioning of the AFQMC/pt2CCSD energy. Compared to the canonical formulation, the term responsible for the quadratic growth of the variance vanishes in the LNO formulation, and the fragment projector compresses one occupied index of the rate-limiting tensor contraction onto the local orbitals of the fragment. As a result, the overall cost of the method grows quadratically with the number of fragments at fixed total statistical error, and the dominant cost of sampling the local energy within each fragment drops from $O(N^5)$ in the canonical orbital count to $O(n_I n^4)$ in the fragment basis.

The benchmarks show that LNO-AFQMC/pt2CCSD reaches chemical accuracy with respect to the canonical reference with an LIS much smaller than the entire system. For the (H$_2$O)$_{17}$ cluster, the $\Delta_{\text{MP2}}$-corrected total energy is within chemical accuracy of the canonical result when the largest LIS contains about half of the orbitals of the entire system, and the extrapolated energy agrees with the reference within the stochastic error. For the singlet--quintet splitting of Fe(H$_2$O)$_6^{2+}$, the $\Delta_{\text{MP2}}$-corrected energy of each spin state reaches chemical accuracy at $\xi = 10^{-5}$, where the largest LIS contains about $60\%$ of all orbitals. For the 22 molecules of the ISOL24 subset, the root-mean-square deviation of the $\Delta_{\text{MP2}}$-corrected LNO total energies from the canonical ones is $1.1$~m$E_h$ from $\xi = 3\times10^{-6}$ onward, and that of the 11 isomerization energies is $0.7$ to $0.8$~kcal/mol; both are at the level of the stochastic error of the comparison, as are the values obtained from the linear extrapolation against $\Delta_{\text{MP2}}$ ($0.95$~m$E_h$ and $0.69$~kcal/mol).

In the final application, the extrapolated LNO-AFQMC/pt2CCSD energies place the triplet and quintet states of \textbf{5a} within 1 kcal/mol of each other, whereas DLPNO-CCSD(T) favors the quintet by 16 kcal/mol. The same calculations place the quintet \textbf{TS} of the phenyl migration 8 kcal/mol below the triplet one and give a barrier of about 23 kcal/mol to it from either spin state of \textbf{5a}, in agreement with experiment. A definitive determination of the mechanism requires a more detailed study that includes spin--orbit coupling and the MECP of the \textbf{5a} spin flip, as well as more sampling to resolve the spin gap.

In the work that introduced AFQMC/pt2CCSD~\cite{zhang2026size}, the method was shown to be both size extensive and robust against infrared divergence. These properties make it attractive for systems with low-lying excitations, such as metals and large conjugated systems, and in particular for the noncovalent interactions of $\pi$-stacked complexes in the S22~\cite{jurecka2006benchmark} and L7~\cite{sedlak2013accuracy} data sets, for which CCSD(T) and diffusion Monte Carlo (DMC) disagree at the level of several kcal/mol~\cite{schafer2025understanding}. For such systems, reaching the complete basis set limit with canonical AFQMC/pt2CCSD can be very expensive, whereas LNO-AFQMC/pt2CCSD is better suited to address these questions.

The computational bottleneck of the present implementation is no longer the AFQMC sampling but the LNO-CCSD calculation that provides the trial wavefunction, which costs $O(n^6)$ in each fragment. The stochastic tensor contraction (STC) approach of Sun and Chan~\cite{sun2026stochastic} offers a way to accelerate this step: STC-CCSD samples the rate-limiting contractions of coupled-cluster theory and thereby reduces the cost of CCSD to $O(N^4)$ at fixed absolute error. Adopting STC-CCSD as the fragment solver would therefore bring the cost of each fragment to $O(n^4)$, matching the AFQMC scaling at fixed $n_I$.

The remaining system-wide MP2, which costs $O(N^5)$, is needed (i) to construct the fragment 1RDMs from which the LNOs are built and (ii) to obtain the $\Delta_{\text{MP2}}$ correction that accelerates the convergence of the LNO energy. Its cost can be reduced by the mature family of local MP2 methods, based on pair domains~\cite{schutz1999low}, Laplace-transformed atomic-orbital formulations~\cite{ayala1999linear}, pair natural orbitals~\cite{pinski2015sparse}, or by the STC formulation of MP2 recently introduced by Sun and Chan~\cite{sun2026stochasticmp2}.

\section{Supplementary Material}
The supplementary material contains the derivation of the LNO-AFQMC/pt2CCSD fragment energy expressions (Sec.~S1); an analysis of size extensivity in LNO-AFQMC with HF and CISD guiding wavefunctions (Sec.~S2); the energies at each LNO threshold and their extrapolation against $\Delta_{\text{MP2}}$ for the (H$_2$O)$_{17}$ cluster, Fe(H$_2$O)$_6^{2+}$, and the subset of the ISOL24 data set (Secs.~S3--S5); and, for \textbf{5a} and \textbf{TS}, the energies at each LNO threshold, the analysis of the DFT/B3LYP electronic structure, and the thermal corrections (Sec.~S6).

\section{Acknowledgements}
This work was supported by DOE grant DE-SC0025943. Y.Z. thanks Hong-Zhou Ye for discussions and NSF ACCESS for providing computational resources through the project CHE240162.

\section{Author Declarations}
\subsection*{Conflict of Interest}
The authors have no conflicts to disclose.

\section{Data Availability}
All calculations were carried out within the \textsc{PySCF} ecosystem~\cite{sun2020recent}. The mean-field, canonical MP2, and canonical coupled-cluster calculations used \textsc{PySCF} itself. The construction of the LNOs and the fragment MP2 and CCSD calculations used Hong-Zhou Ye's \textsc{PySCF-Forge}~\cite{ye2024periodic}, available at \url{https://github.com/hongzhouye/pyscf-forge}. The LNO-AFQMC/pt2CCSD calculations used \textsc{trot}, an extension package of \textsc{PySCF} for AFQMC, available on the lno branch (commit hash: 87da6336e6a0ce2912f0273c8c450ddb96c5da32) of \url{https://github.com/zh-yichi/trot.git}. The numerical data underlying all figures and tables, together with the input scripts needed to reproduce them, are available in the authors' repository at \url{https://github.com/zh-yichi/lno_afqmc_data}.

\bibliography{ref}

\onecolumngrid
\clearpage
\foreach \sipage in {1,...,28}{%
  \null\thispagestyle{empty}%
  \begin{tikzpicture}[remember picture,overlay]
    \node[inner sep=0pt] at (current page.center) {\includegraphics[page=\sipage]{si.pdf}};
  \end{tikzpicture}%
  \clearpage
}

\end{document}